\pdfoutput=1
\documentclass[12pt,a4paper]{article}
\usepackage{dcolumn} 
\usepackage{siunitx} 
\usepackage{booktabs} 
\usepackage{ifthen} 
\newboolean{pdflatex}
\setboolean{pdflatex}{true} 

\newboolean{articletitles}
\setboolean{articletitles}{true} 

\newboolean{uprightparticles}
\setboolean{uprightparticles}{false} 

\def\paperauthors{LHCb collaboration} 
\def\paperasciititle{Observation of new singly charmed baryon states in B0bar -> D0 p pbar decays} 
\def\papertitle{Observation of new singly charmed baryon states in \btodpp decays} 
\def\paperkeywords{{High Energy Physics}, {LHCb}} 
\def\papercopyright{\the\year\ CERN for the benefit of the LHCb collaboration} 
\def\paperlicence{CC BY 4.0 licence}
\def\paperlicenceurl{https://creativecommons.org/licenses/by/4.0/}

\newif\ifEnableSectionTOCLinks
\EnableSectionTOCLinksfalse 

\usepackage[top=1in, bottom=1.25in, left=1in, right=1in]{geometry}

\usepackage{microtype}
\usepackage{lineno}  
\usepackage{xspace} 
\usepackage{caption} 

\usepackage{graphicx}  
\usepackage{color}
\usepackage{colortbl}
\graphicspath{{./figs/}} 

\usepackage{amsmath} 
\usepackage{amssymb}
\usepackage{amsfonts}
\usepackage{upgreek} 

\usepackage[normalem]{ulem} 

\newcommand*\patchAmsMathEnvironmentForLineno[1]{%
\expandafter\let\csname old#1\expandafter\endcsname\csname #1\endcsname
\expandafter\let\csname oldend#1\expandafter\endcsname\csname
end#1\endcsname
 \renewenvironment{#1}%
   {\linenomath\csname old#1\endcsname}%
   {\csname oldend#1\endcsname\endlinenomath}%
}
\newcommand*\patchBothAmsMathEnvironmentsForLineno[1]{%
  \patchAmsMathEnvironmentForLineno{#1}%
  \patchAmsMathEnvironmentForLineno{#1*}%
}
\AtBeginDocument{%
\patchBothAmsMathEnvironmentsForLineno{equation}%
\patchBothAmsMathEnvironmentsForLineno{align}%
\patchBothAmsMathEnvironmentsForLineno{flalign}%
\patchBothAmsMathEnvironmentsForLineno{alignat}%
\patchBothAmsMathEnvironmentsForLineno{gather}%
\patchBothAmsMathEnvironmentsForLineno{multline}%
\patchBothAmsMathEnvironmentsForLineno{eqnarray}%
}

\usepackage[pdftex,
            pdfauthor={\paperauthors},
            pdftitle={\paperasciititle},
            pdfkeywords={\paperkeywords}]{hyperref}
\usepackage{hyperxmp}
\hypersetup{
    pdfcopyright={Copyright (C) \papercopyright},
    pdflicenseurl={\paperlicenceurl}
}

\usepackage[colorinlistoftodos,textsize=scriptsize]{todonotes}

\usepackage[bottom,flushmargin,hang,multiple]{footmisc}

\usepackage[all]{hypcap} 

\usepackage{xspace} 
\usepackage{upgreek}

\def\lhcb   {\mbox{LHCb}\xspace}

\def\babar  {\mbox{BaBar}\xspace}

\def\MagUp {\mbox{\em Mag\kern -0.05em Up}\xspace}

\ifdefined\ifuprightparticles
\else
\newboolean{uprightparticles}
\setboolean{uprightparticles}{false} 
\fi

\ifthenelse{\boolean{uprightparticles}}%
{

 \def\Ppi         {\ensuremath{\uppi}\xspace}

 \def\PDelta      {\ensuremath{\Delta}\xspace}                 
 \def\PXi         {\ensuremath{\Xi}\xspace}                 
 \def\PLambda     {\ensuremath{\Lambda}\xspace}                 
 \def\PSigma      {\ensuremath{\Sigma}\xspace}                 
 \def\POmega      {\ensuremath{\Omega}\xspace}                 
 \def\PUpsilon    {\ensuremath{\Upsilon}\xspace}
 \let\oldPi\Pi
 \def\PPi         {\ensuremath{\oldPi}\xspace}

 \def\PB      {\ensuremath{\mathrm{B}}\xspace}                 
 \def\PD      {\ensuremath{\mathrm{D}}\xspace}                 

 \def\PK      {\ensuremath{\mathrm{K}}\xspace}                 
 \def\Pb      {\ensuremath{\mathrm{b}}\xspace}                 
 \def\Pc      {\ensuremath{\mathrm{c}}\xspace}                 
 \def\Pd      {\ensuremath{\mathrm{d}}\xspace}                 

 \def\Pp      {\ensuremath{\mathrm{p}}\xspace}                 

 \def\Ps      {\ensuremath{\mathrm{s}}\xspace}                 
                  
 \def\Pu      {\ensuremath{\mathrm{u}}\xspace}                 
 \def\thebaroffset{0.0em}
}
{

 \def\Ppi         {\ensuremath{\pi}\xspace}

 \mathchardef\PDelta="7101
 \mathchardef\PXi="7104
 \mathchardef\PLambda="7103
 \mathchardef\PSigma="7106
 \mathchardef\POmega="710A
 \mathchardef\PUpsilon="7107
 \mathchardef\PPi="7105
 \def\PB      {\ensuremath{B}\xspace}                 
 \def\PD      {\ensuremath{D}\xspace}                 

 \def\PK      {\ensuremath{K}\xspace}                 
 \def\Pb      {\ensuremath{b}\xspace}                 
 \def\Pc      {\ensuremath{c}\xspace}                 
 \def\Pd      {\ensuremath{d}\xspace}                 

 \def\Pp      {\ensuremath{p}\xspace}                 

 \def\Ps      {\ensuremath{s}\xspace}                 
                  
 \def\Pu      {\ensuremath{u}\xspace}                 
 \def\thebaroffset{0.18em}
}
\newcommand{\offsetoverline}[2][\thebaroffset]{\kern #1\overline{\kern -#1 #2}}%

\makeatletter
\ifcase \@ptsize \relax
  \newcommand{\miniscule}{\@setfontsize\miniscule{4}{5}}
\or
  \newcommand{\miniscule}{\@setfontsize\miniscule{5}{6}}
\or
  \newcommand{\miniscule}{\@setfontsize\miniscule{5}{6}}
\fi
\makeatother

\DeclareRobustCommand{\optbar}[1]{\shortstack{{\miniscule (\rule[.5ex]{1.25em}{.18mm})}
  \\ [-.7ex] $#1$}}

\def\uquark    {{\ensuremath{\Pu}}\xspace}

\def\dquark    {{\ensuremath{\Pd}}\xspace}

\def\squark    {{\ensuremath{\Ps}}\xspace}

\def\cquark    {{\ensuremath{\Pc}}\xspace}

\def\bquark    {{\ensuremath{\Pb}}\xspace}

\def\pion   {{\ensuremath{\Ppi}}\xspace}

\def\pip    {{\ensuremath{\pion^+}}\xspace}
\def\pim    {{\ensuremath{\pion^-}}\xspace}

\def\kaon    {{\ensuremath{\PK}}\xspace}

\def\KorKbar {\kern \thebaroffset\optbar{\kern -\thebaroffset \PK}{}\xspace}

\def\Km      {{\ensuremath{\kaon^-}}\xspace}

\def\D       {{\ensuremath{\PD}}\xspace}

\def\DorDbar {\kern \thebaroffset\optbar{\kern -\thebaroffset \PD}\xspace}
\def\Dz      {{\ensuremath{\D^0}}\xspace}

\def\Dp      {{\ensuremath{\D^+}}\xspace}
\def\Dm      {{\ensuremath{\D^-}}\xspace}

\def\DpDm    {\ensuremath{\Dp {\kern -0.16em \Dm}}\xspace}

\def\B       {{\ensuremath{\PB}}\xspace}
\def\Bbar    {{\ensuremath{\offsetoverline{\PB}}}\xspace}

\def\BorBbar {\kern \thebaroffset\optbar{\kern -\thebaroffset \PB}\xspace}

\def\Bzb     {{\ensuremath{\Bbar{}^0}}\xspace}
\def\Bd      {{\ensuremath{\B^0}}\xspace}

\def\BdorBdbar {\kern \thebaroffset\optbar{\kern -\thebaroffset \Bd}\xspace}

\def\Bs      {{\ensuremath{\B^0_\squark}}\xspace}

\def\BsorBsbar {\kern \thebaroffset\optbar{\kern -\thebaroffset \Bs}\xspace}

\def\Y#1S{\ensuremath{\PUpsilon{(#1S)}}\xspace}

\def\proton      {{\ensuremath{\Pp}}\xspace}
\def\antiproton  {{\ensuremath{\overline \proton}}\xspace}

\def\Deltares    {{\ensuremath{\PDelta}}\xspace}

\def\Lz          {{\ensuremath{\PLambda}}\xspace}

\def\LorLbar     {\kern \thebaroffset\optbar{\kern -\thebaroffset \PLambda}\xspace}

\def\Sigmares    {{\ensuremath{\PSigma}}\xspace}

\def\Lc          {{\ensuremath{\Lz^+_\cquark}}\xspace}

\def\Sigmac       {{\ensuremath{\Sigmares_\cquark}}\xspace}
\def\Sigmacp      {{\ensuremath{\Sigmares_\cquark^+}}\xspace}

\def\Lb           {{\ensuremath{\Lz^0_\bquark}}\xspace}

\def\to                 {\ensuremath{\rightarrow}\xspace}

\def\AT#1     {\ensuremath{A_{\mathrm{T}}^{#1}}\xspace}           

\def\C#1      {\ensuremath{\mathcal{C}_{#1}}\xspace}                       
\def\Cp#1     {\ensuremath{\mathcal{C}_{#1}^{'}}\xspace}                    
\def\Ceff#1   {\ensuremath{\mathcal{C}_{#1}^{\mathrm{(eff)}}}\xspace}        
\def\Cpeff#1  {\ensuremath{\mathcal{C}_{#1}^{'\mathrm{(eff)}}}\xspace}       
\def\Ope#1    {\ensuremath{\mathcal{O}_{#1}}\xspace}                       
\def\Opep#1   {\ensuremath{\mathcal{O}_{#1}^{'}}\xspace}                    

\newcommand{\aunit}[1]{\ensuremath{\text{\,#1}}}       

\newcommand{\tev}{\aunit{Te\kern -0.1em V}\xspace}
\newcommand{\gev}{\aunit{Ge\kern -0.1em V}\xspace}
\newcommand{\mev}{\aunit{Me\kern -0.1em V}\xspace}
\newcommand{\kev}{\aunit{ke\kern -0.1em V}\xspace}
\newcommand{\ev}{\aunit{e\kern -0.1em V}\xspace}
\newcommand{\gevgev}{\ensuremath{\gev^2}\xspace} 
\newcommand{\mevc}{\ensuremath{\aunit{Me\kern -0.1em V\!/}c}\xspace}
\newcommand{\gevc}{\ensuremath{\aunit{Ge\kern -0.1em V\!/}c}\xspace}
\newcommand{\mevcc}{\ensuremath{\aunit{Me\kern -0.1em V\!/}c^2}\xspace}
\newcommand{\gevcc}{\ensuremath{\aunit{Ge\kern -0.1em V\!/}c^2}\xspace}

\def\fm   {\aunit{fm}\xspace}

\def\fb   {\ensuremath{\aunit{fb}}\xspace}
\def\invfb   {\ensuremath{\fb^{-1}}\xspace}

\newcommand{\chisq}{\ensuremath{\chi^2}\xspace}

\newcommand{\chisqip}{\ensuremath{\chi^2_{\text{IP}}}\xspace}

\def\gsim{{~\raise.15em\hbox{$>$}\kern-.85em
          \lower.35em\hbox{$\sim$}~}\xspace}
\def\lsim{{~\raise.15em\hbox{$<$}\kern-.85em
          \lower.35em\hbox{$\sim$}~}\xspace}

\def\pt         {\ensuremath{p_{\mathrm{T}}}\xspace}

\def\tell1  {TELL1\xspace}
\def\ukl1   {UKL1\xspace}

\newcommand{\ie}{\mbox{\itshape i.e.}\xspace}

\newcommand{\phz}{\phantom{0}}

\newcommand{\lhcborcid}[1]{\href{https://orcid.org/#1}{\hspace*{0.1em}\raisebox{-0.45ex}{\includegraphics[width=1em]{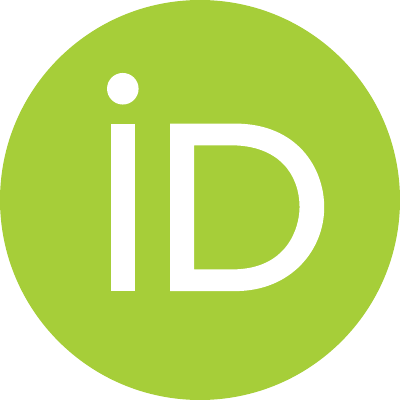}}}}

\hypersetup{
  colorlinks   = true, 
  urlcolor     = blue, 
  linkcolor    = blue, 
  citecolor    = red   
}

\ifEnableSectionTOCLinks
    \usepackage[explicit]{titlesec} 
    
    \let\oldcontentsline\contentsline
    \renewcommand

    \titleformat{\section}{\normalfont\Large\bf}{\hyperlink{tocsection.\thesection}{{\thesection} \parbox[t]{\dimexpr\textwidth-1pc}{#1}}}{1pc}{}

    \titleformat{\subsection}{\normalfont\bf}{\hyperlink{tocsubsection.\thesubsection}{{\thesubsection} \parbox[t]{\dimexpr\textwidth-1pc}{#1}}}{1pc}{}

    \titleformat{name=\section,numberless}[display]{}{}{0pt}{\normalfont\Huge\bfseries #1}
\fi

\usepackage{cite} 
\usepackage{LHCb/mciteplus}
\makeatletter
\g@addto@macro\bfseries{\boldmath}
\makeatother

\usepackage{nicefrac}

\def\btodpp {\Bzb \to \Dz \proton \antiproton}
\def\mppbar {\ensuremath{m_{\proton \antiproton}}\xspace}
\def\mDp {\ensuremath{m_{\Dz \proton}}\xspace}

\newcommand{\qnLc}[1]{\ensuremath{\Lz_{\cquark}(#1)^{+}}\xspace}
\newcommand{\qnSc}[1]{\ensuremath{\Sigmares_{\cquark}(#1)^{+}}\xspace}
\newcommand{\Lcone}{\ensuremath{\PLambda_{c} (\text{2815})^{+}}\xspace}
\newcommand{\Lctwo}{\ensuremath{\PLambda_{c} (\text{3260})^{+}}\xspace}
\newcommand{\Lcthr}{\ensuremath{\PLambda_{c} (\text{2980})^{+}}\xspace}

\newcommand{\myaunit}[1]{\ensuremath{\text{\,#1}}}   
\newcommand{\mytev}{\myaunit{Te\kern -0.1em V}\,}
\newcommand{\mygev}{\myaunit{Ge\kern -0.1em V}\,}
\newcommand{\mymev}{\myaunit{Me\kern -0.1em V}\,}
\newcommand{\mykev}{\myaunit{ke\kern -0.1em V}\,}
\newcommand{\myev}{\myaunit{e\kern -0.1em V}\,}
 
\newcommand{\mymevc}{\ensuremath{\myaunit{Me\kern -0.1em V\!/}c}\,}
\newcommand{\mygevc}{\ensuremath{\myaunit{Ge\kern -0.1em V\!/}c}\,}
\newcommand{\mymevcc}{\ensuremath{\myaunit{Me\kern -0.1em V\!/}c^2}\,}
\newcommand{\mygevcc}{\ensuremath{\myaunit{Ge\kern -0.1em V\!/}c^2}\,}
\usepackage{longtable} 

\begin{document}

\renewcommand{\thefootnote}{\fnsymbol{footnote}}
\setcounter{footnote}{1}


\begin{titlepage}
\pagenumbering{roman}

\vspace*{-1.5cm}
\centerline{\large EUROPEAN ORGANIZATION FOR NUCLEAR RESEARCH (CERN)}
\vspace*{1.5cm}
\noindent
\begin{tabular*}{\linewidth}{lc@{\extracolsep{\fill}}r@{\extracolsep{0pt}}}
\ifthenelse{\boolean{pdflatex}}
{\vspace*{-1.5cm}\mbox{\!\!\!\includegraphics[width=.14\textwidth]{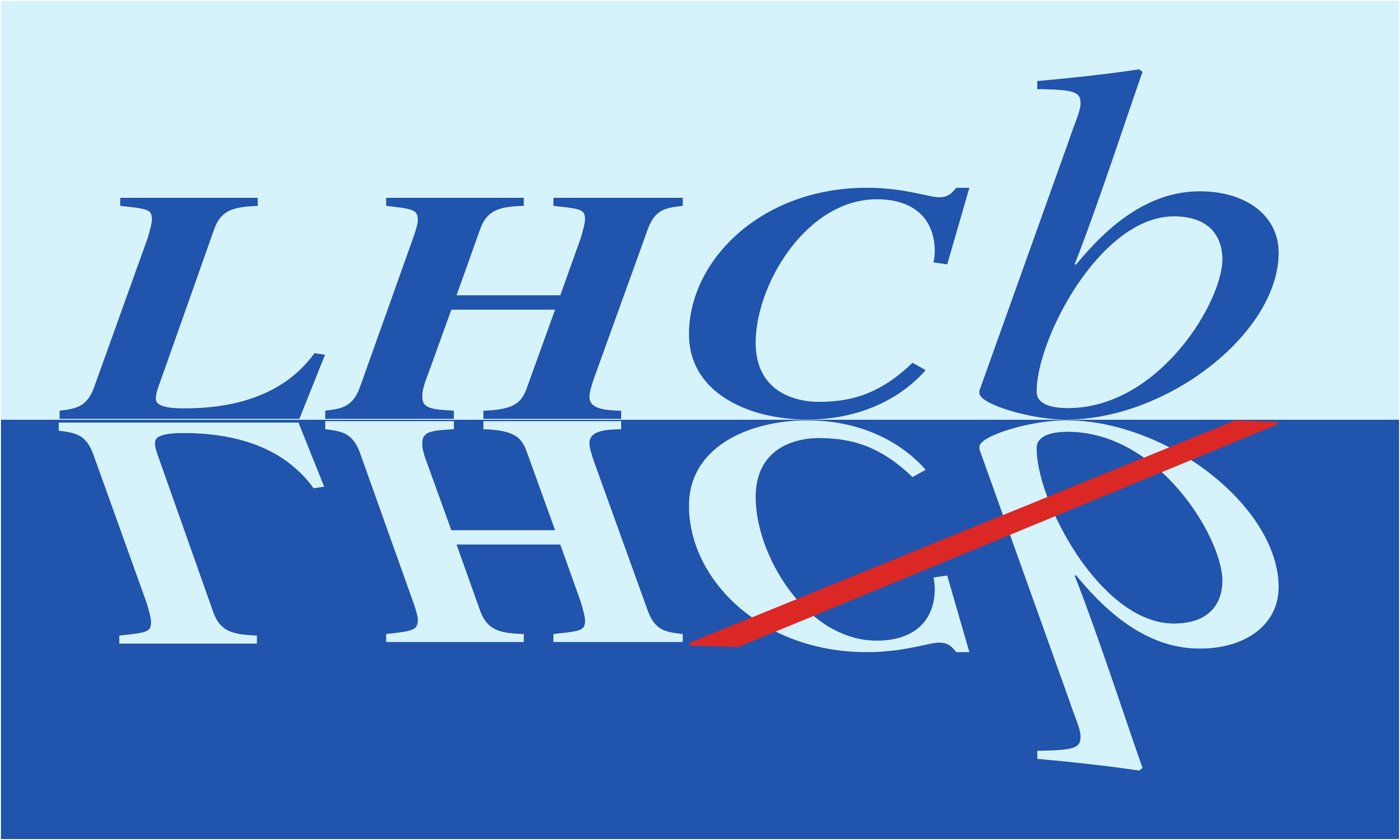}} & &}%
{\vspace*{-1.2cm}\mbox{\!\!\!\includegraphics[width=.12\textwidth]{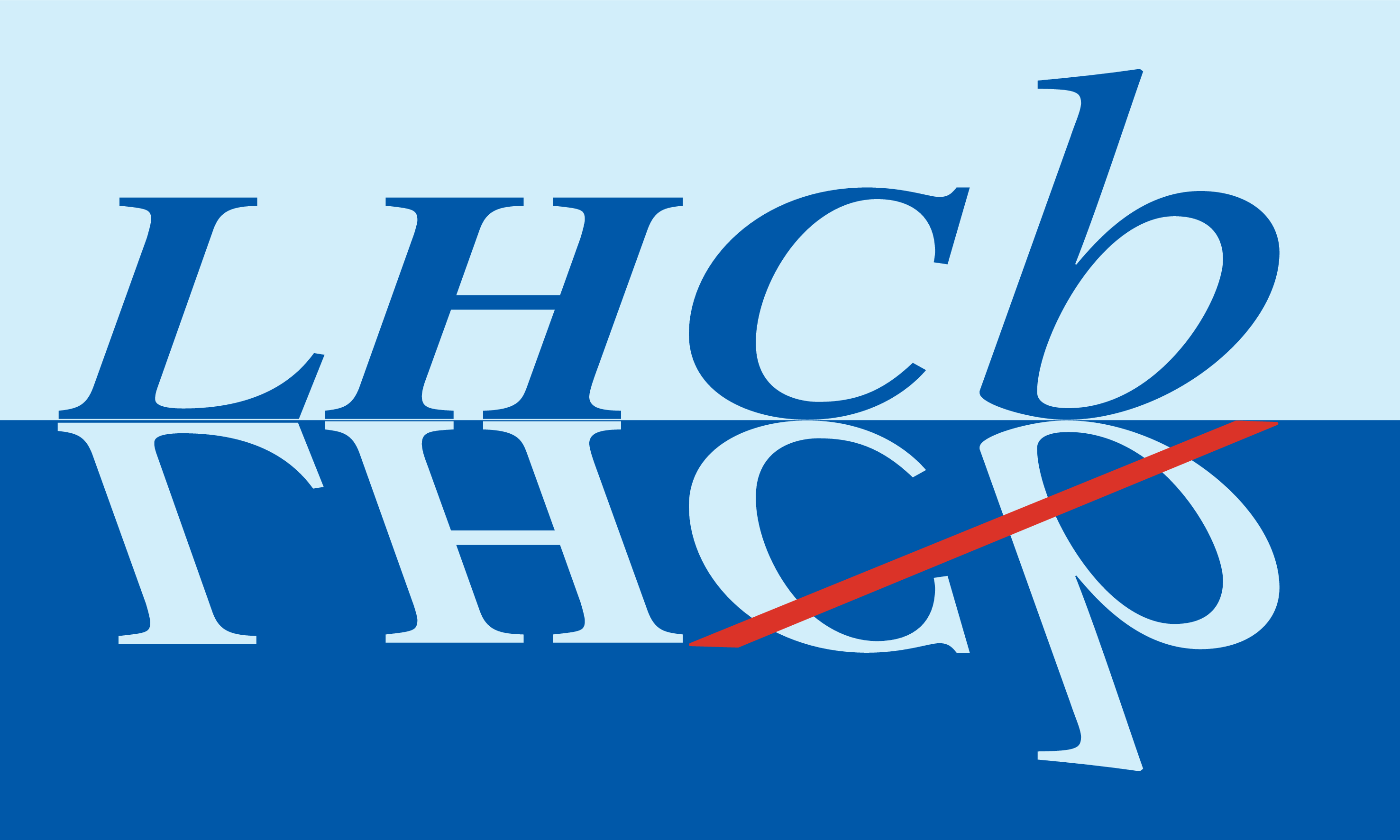}} & &}%
\\
 & & CERN-EP-2026-309 \\  
 & & LHCb-PAPER-2026-003 \\  
 & & December 4, 2026 \\ 
 & & \\
\end{tabular*}

\vspace*{4.0cm}

{\normalfont\bfseries\boldmath\huge
\begin{center}
  \papertitle 
\end{center}
}

\vspace*{2.0cm}

\begin{center}

\paperauthors\footnote{Authors are listed at the end of this Letter.}
\end{center}

\vspace{\fill}

\begin{abstract}
  \noindent
An amplitude analysis of the $\btodpp$ decay is performed for the first time, using proton-proton collision data collected with the \lhcb detector at center-of-mass energies of 7, 8 and 13\tev, corresponding to an integrated luminosity of 9\invfb.
Two new excited charmed baryons, provisionally named  $\PLambda_c(2980)^+$ and $\PLambda_c(3260)^+$, are observed decaying into the $\Dz\proton$ final state. Their masses and widths are measured to be
\begin{equation*}
 \begin{aligned}
M(\PLambda_c(2980)^+) &= 2977^{\:+\:5}_{\:-\:8} \pm 20\mev, \quad \Gamma(\PLambda_c(2980)^+) = 139^{\:+\:\phz8\:+\:35}_{\:-\:15\:-\:31}\mev, \\
M(\PLambda_c(3260)^+) &= 3261^{\:+\:8\:+\:20}_{\:-\:7\:-\:23}\mev, \quad \Gamma(\PLambda_c(3260)^+) = 203 \pm 16 {}^{\:+\:38}_{\:-\:41}\mev,
 \end{aligned}
\end{equation*}
where the first uncertainties are statistical and the second systematic. The spin-parities of the $\PLambda_c(2980)^+$ and $\PLambda_c(3260)^+$ states are measured to be $\nicefrac{1}{2}^-$ and $\nicefrac{3}{2}^{-}$, with a significance of more than 4 and 5 standard deviations, respectively.
\end{abstract}

\vspace*{2.0cm}

\begin{center}
  Submitted to
  Phys.~Rev.~Lett.
\end{center}

\vspace{\fill}

{\footnotesize 
\centerline{\copyright~\papercopyright. \href{\paperlicenceurl}{\paperlicence}.}}
\vspace*{2mm}

\end{titlepage}


\newpage
\setcounter{page}{2}
\mbox{~}
%


\renewcommand{\thefootnote}{\arabic{footnote}}
\setcounter{footnote}{0}


\cleardoublepage


\pagestyle{plain} 
\setcounter{page}{1}
\pagenumbering{arabic}



Spectroscopy of singly charmed baryons offer a unique laboratory for testing quantum chromodynamics~(QCD) in the nonperturbative regime.
In this type of particles, heavy-quark symmetry allows the charm quark to be treated as a spectator to the dynamics of the light degrees of freedom. 
The spin, isospin, and orbital excitations of the light diquark system, together with its coupling to the heavy quark, give rise to a rich spectrum of excited states~\cite{Migura:2006ep,PhysRevD.75.014006,Chen_2022}.
If the light quarks are $\uquark$ and $\dquark$ quarks, respectively, these charm baryons are classified into the isospin-singlet $\Lc$ and isospin-triplet $\Sigmac$ families. A series of $\Lc$ and $\Sigmac$ states with masses extending from about 2.2\gev to 4.0\gev has been predicted under a relativistic quark-diquark picture~\cite{Ebert:2011kk} (natural units with $c=\hbar=1$ are used throughout the Letter).  
However, experimentally, $\Lc$ or $\Sigmac$ states above 3.0\gev are poorly studied~\cite{PDG2026}. Searches for such high-mass states therefore probe an unexplored region of the spectrum and provide a direct test of QCD-inspired theories~\cite{Ebert:2011kk, Yoshida:2015tia}.

Baryonic $\bquark$-hadron decays provide a clean environment for studying the spectroscopy of singly charmed baryons.
For instance, an amplitude analysis of the $\Lb \to \Dz \proton \pim$ decay led to the observation of the $\qnLc{2860}$ state and a first-time measurement of the spin-parity of the $\qnLc{2940}$ state~\cite{LHCb-PAPER-2016-061} (inclusion of charge-conjugate processes is implied throughout this Letter).  
The ${\btodpp}$ decay provides an independent environment to study singly charmed baryons, whose production dynamics in $\Lb$ and $\Bzb$ two-body decays could differ~\cite{Datta:1998ex,Cheng:2001ub,Bevan:2014iga}.
A $\Dz \proton$ mass-spectrum analysis \cite{PhysRevD.89.034005} using \babar data of the ${\btodpp}$ decay~\cite{PhysRevD.85.092017} indicated an excess with a mass of approximately $3.2 \gev$. It is considered as a candidate of the $2D$ $\Lc$ state with a spin-parity of $\nicefrac{3}{2}^+$ or $\nicefrac{5}{2}^+$, the $1F$ $\Lc$ state with a spin-parity of $\nicefrac{5}{2}^-$ or $\nicefrac{7}{2}^-$~\cite{Chen:2014nyo}, or the $\D^* \Deltares$ hadronic molecule with a spin-parity of $\nicefrac{3}{2}^-$ or $\nicefrac{5}{2}^-$~\cite{Ortega:2014eoa}.

Compared with the $\Dz\proton$ and $\proton\antiproton$ mass-spectrum studies of Refs.~\cite{PhysRevD.89.034005,PhysRevD.85.092017}, an amplitude analysis of the $\btodpp$ mode can exploit the full multidimensional decay kinematics to account for reflections and coherent backgrounds properly~\cite{LHCb-PAPER-2016-061}, leading to a more precise measurement of the properties of the intermediate states. It can also utilize the angular information to identify the spin-parity quantum number of the excited states, leading to a better understanding of their nature~\cite{Ebert:2011kk, Chen:2014nyo, Ortega:2014eoa}. In this Letter, the first amplitude analysis of $\btodpp$ decay is presented. The analysis is based on proton-proton 
($\proton \proton$) collision data at center-of-mass energies of 7, 8 and 13\tev, collected by the LHCb experiment during the years 2011, 2012  and 2015--2018, corresponding to an integrated luminosity of about 1, 2 and 6\invfb, respectively.

The LHCb detector~\cite{LHCb-DP-2008-001,LHCb-DP-2014-002} is a single-arm forward spectrometer covering the pseudorapidity range $2 < \eta < 5$, designed for studies of particles containing $b$ or $c$ quarks. The online event selection is performed by a trigger~\cite{LHCb-DP-2012-004}, which consists of a hardware stage, based on information from the calorimeter and muon systems, followed by a software stage, which applies a full event reconstruction.
Triggered data further undergo a centralized, offline processing step to deliver physics-analysis-ready data across the entire \lhcb physics program~\cite{Stripping},
and an offline momentum scale calibration is performed to improve the precision of mass measurements~\cite{LHCb-PAPER-2012-048,LHCb-PAPER-2013-011}.  
Simulation, which is required to model the detector acceptance and to optimise the event selections, is produced using the software packages described in Refs.~\cite{Sjostrand:2007gs,LHCb-PROC-2010-056, Lange:2001uf, davidson2015photos, Allison:2006ve, *Agostinelli:2002hh, LHCb-PROC-2011-006} and further corrected using the approaches outlined in Refs.~\cite{LHCb-DP-2018-001, Poluektov:2014rxa}. Decay kinematics of the $\btodpp$ process are assumed to follow a phase-space distribution in the simulation.

Samples of $\btodpp$ decays are reconstructed with $\Dz$ candidates formed through the $\Km \pip$ final state. All final-state particles are required to have a good track-fit quality, to have particle identification (PID) responses consistent with their respective mass hypotheses~\cite{LHCb-DP-2018-001}, and to be inconsistent with originating from any primary vertex (PV). The $\Dz$ 
decay vertex is required to be significantly displaced from any PV. Each $\Dz$ candidate is required to have a mass within $23\mev$, which corresponds to three times the mass resolution, of the known $\Dz$ mass~\cite{PDG2026}. The decay vertex of the $\Bzb$ candidate must be well reconstructed and also significantly displaced from any PV. 
The angle between the reconstructed momentum vector and flight direction, denoted $\phi_F$, of the $\Bzb$ candidate is required to be close to zero. 
To suppress the contamination from direct $\Bzb\to \Km \pip \proton \antiproton$ decays, the $\Dz$ vertex is required to be downstream of the $\Bzb$ decay vertex along the $z$-axis.

To further suppress combinatorial background, a multivariate classifier, based on the Boosted Decision Trees (BDT) algorithm~\cite{Breiman,AdaBoost} implemented in the TMVA toolkit~\cite{Hocker:2007ht,*TMVA4}, is employed. 
The following discriminating variables are used: the minimum transverse momentum ($\pt$) and PID information of the $\proton$ and $\antiproton$ candidates;  the minimum $\pt$ and the maximum \chisqip of the $\Km$ and $\pip$ candidates; the lifetime, $\phi_F$ and flight distance significance of the $\Dz$ candidate; and $\pt$, momentum, $\phi_F$ and the vertex fit $\chisq$ of the $\Bzb$ candidate. Here $\chisqip$ is defined as the difference in the $\chisq$ of the vertex fit for a given PV reconstructed with and without the considered particle. The BDT classifier  is trained using a
simulated $\btodpp$ sample as signal proxy and 
data candidates with $5380< m(\Dz \proton \antiproton) < 5530$\mev are used for the background. The optimal working point on the BDT response is determined by maximizing the significance times purity of the expected signal.

\begin{figure}[tb]
  \begin{center}
    \includegraphics[width=0.49\linewidth]{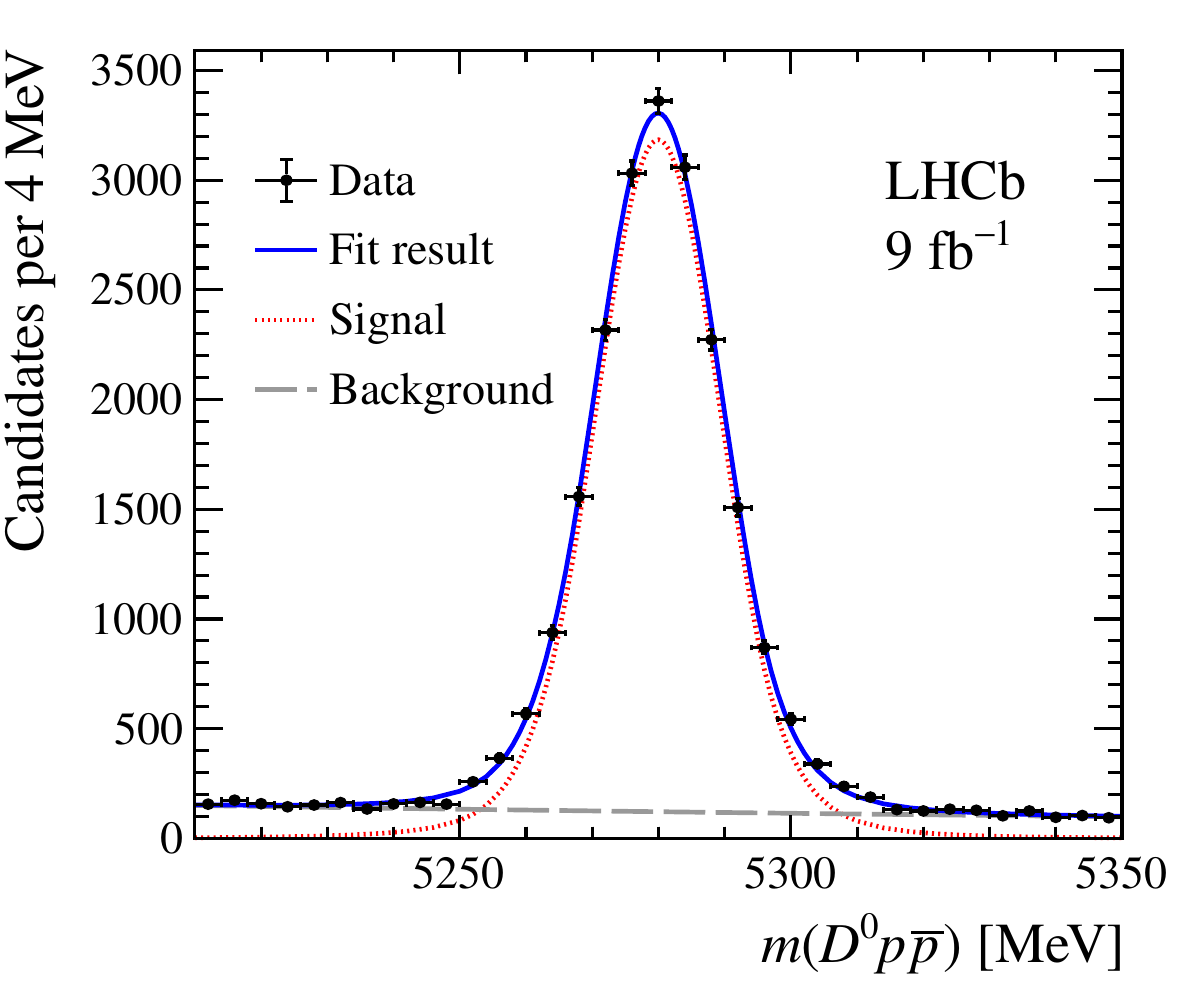}
    \includegraphics[width=0.49\linewidth]{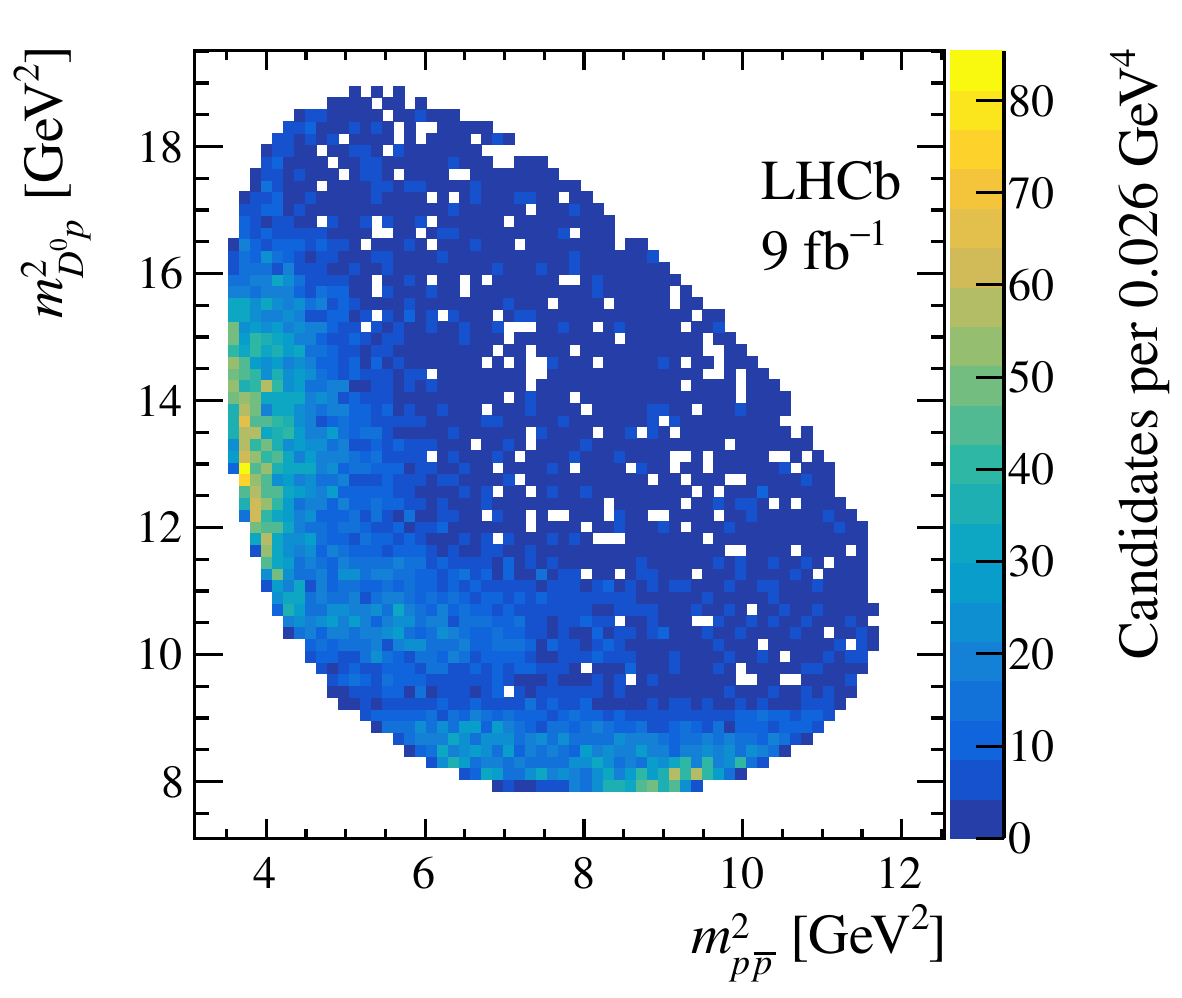}
    \vspace*{-0.5cm}
  \end{center}
  \caption{
    (left) Invariant-mass distribution of the selected 
$\btodpp$ candidates with the fit result overlaid. (right) The Dalitz-plot distribution of the candidates in the signal region.}
  \label{fig:massfit}
\end{figure}

An extended unbinned maximum-likelihood fit to the invariant-mass spectrum of the reconstructed \Bzb meson candidate is performed.  The invariant mass is calculated with a kinematic fit applied to the full decay chain~\cite{Hulsbergen:2005pu} to improve the \Bzb candidate mass resolution, constraining the \Bzb candidate to originate from the associated PV and the \Dz candidate mass to its known value~\cite{PDG2026}. The invariant-mass fit uses a model consisting of a Crystal Ball function~\cite{Skwarnicki:1986xj} for the signal and an exponential function for the background, as 
shown in Fig.~\ref{fig:massfit}. 
The signal window is defined as $20$\mev around the known \Bzb mass~\cite{PDG2026}. There are $18\,370\pm150$ signal decays inside the signal window and the sample purity is estimated to be over 94\%. 
The Dalitz-plot distribution of the selected signal candidates is shown in Fig.~\ref{fig:massfit}. The near-threshold enhancements 
in the $\Dz \proton$ and $\proton \antiproton$ mass distributions are clearly 
visible. Additionally, a distinct band is present around $m^2(\Dz\proton) = 10\gevgev$, suggesting the existence of a potential new charmed baryon. \par

An amplitude analysis is carried out to study the intermediate states in the $\btodpp$ decay.
Kinematic variables entering the amplitude analyses pass a second kinematic fit~\cite{Hulsbergen:2005pu}, in which the \Bzb candidate mass is additionally constrained to its known value~\cite{PDG2026}. 
The amplitude construction is based on the helicity formalism \cite{JACOB1959404} with two decay sequences considered, $\Bzb \to \Dz X (\to \proton \antiproton)$ labeled as the $X$ chain and $\Bzb \to Y(\to \Dz \proton)\antiproton$ labeled as the $Y$ chain. Because no hint of $\Dz\antiproton$ structures, which should appear as a diagonal band in the Dalitz-plot distribution, are seen in Fig.~\ref{fig:massfit}, the contribution from a decay sequence of  $\Bzb \to Z(\to \Dz \antiproton)\proton$ is not considered in the baseline amplitude.
The kinematics of each decay chain 
is characterized using two parameters: one invariant mass \mppbar (\mDp) 
and one helicity angle $\theta_X$ ($\theta_Y$). 
The $X$-chain amplitude is expressed as 
\begin{multline}
\label{eq:matrix_element}
  \mathcal{M}_{\lambda_\proton,\lambda_\antiproton}^{X}(\theta_X,m_{\proton \antiproton})= 
  (-1)^{\frac{1}{2}-\lambda_\antiproton}\sum\limits_{X_n} 
  (-1)^{J_{X_n}}\mathcal{H}^{X_n}_{\lambda_\proton,\lambda_\antiproton} 
  d^{J_{X_n}}_{0,\,\lambda_\proton-\lambda_\antiproton}(\theta_X)\\
  \times B^\prime_{L_\B^{X_n}}(q,q_{0, n},R_B) \left(\frac{q}{M_{B}}\right)^{L_{B}^{X_n}} \, 
  {\rm BW}(m_{\proton\antiproton} | M_{0}^{X_n}, \Gamma_{0}^{X_n} ) \, 
  B^\prime_{L_{X_n}}(q^\prime,q^\prime_{0, n},R) 
  \left(\frac{q^\prime}{M_{0}^{X_n}}\right)^{L_{X_n}},
\end{multline}
where  $M_{0}^{X_n}$ and $\Gamma_{0}^{X_n}$ correspond to the Breit--Wigner mass and width of the $X_n$ state, respectively, $\lambda_{\proton}$ ($\lambda_{\antiproton}$) represents the $\proton(\antiproton)$ helicity in the $X$ rest frame, $X_n$ denotes a possible resonance in the $X$ chain with spin $J_{X_n}$, $\mathcal{H}$ is the complex helicity coupling, $d$ is the Wigner small-$d$ matrix representing the rotation operators that associates the initial and final helicity states of each two-body decay node. The mass dependency of the amplitude is modeled as the product of a Blatt--Weisskopf barrier factor ($B^\prime$) and a relativistic Breit--Wigner function (BW), unless specifically stated otherwise. 
In the Blatt--Weisskopf factor $B^\prime$, $L_{\B}^{X_n}$ ($L_{X_n}$) represents the smallest possible relative orbital angular momentum between the $X_n$ and $\Dz$  particles (proton and antiproton) in the \Bzb ($X_n$) decay, $q$ ($q^\prime$) is the momentum of $X_n$ (proton) in the $\Bzb$ ($X_n$) rest frame, and $q_{0, n}$ ($q^\prime_{0, n}$) denotes the value of $q$ ($q^\prime$) evaluated at the resonance mass. The parameter $R$($R_B$), describing the size of the decaying particle $X_n$(\Bzb), is set to 3$\gev^{-1} \approx 0.6 \fm$. The amplitude of the $Y$ decay chain is constructed following a similar approach.

The amplitudes of the $X$ chain and $Y$ chain are combined coherently to form the total matrix element of the $\btodpp$ process, after a final-state alignment that ensures a consistent initial- and final-state definitions of both amplitudes~\cite{DPD,Wang:2020giv, Habermann:2024sxs}. The total squared modulus of the matrix element is given by

\begin{equation}
  \left| \mathcal{M} \right|^2  = 
\sum\limits_{\lambda_\proton,\lambda_\antiproton}
\left|
{\mathcal{M}}_{\lambda_\proton,\lambda_\antiproton}^{X}
+ \sum\limits_{\lambda_\proton^\prime,\lambda_\antiproton^\prime}
d^{\,\,\frac{1}{2}}_{\lambda_\proton^{\prime},\,\lambda_{\proton}}(\theta_p)
d^{\,\,\frac{1}{2}}_{\lambda_\antiproton^{\prime},\,\lambda_{\antiproton}}(-\theta_\antiproton)
{\mathcal{M}}^{Y}_{\lambda_\proton^\prime,\lambda_\antiproton^\prime}
\right|^2,
\end{equation}
where the alignment angle $\theta_p$ ($\theta_\antiproton$) is defined as the opening angle between the $\Dz$ ($Y$) and $\antiproton$ ($\proton$) in the $\proton$ ($\antiproton$) rest frame.

In the amplitude fit, an unbinned negative log-likelihood is minimized to determine the model parameters. The contribution from residual backgrounds in the signal $\Bzb$ mass window is also incorporated into the likelihood.
The signal PDF is defined as the product of the amplitude squared, the phase-space function, and the signal efficiency. The efficiency is obtained from simulation, where the $\Bzb$ kinematics and the PID responses are corrected to match that of real data.
The background PDF is derived from candidates in the sidebands of the \Dz \proton \antiproton invariant mass, in the intervals [5210, 5230] and [5330, 5350]\mev. The background fraction is fixed to the value obtained from the \Bzb invariant-mass fit.

For the $X$ decay chain, contributions from unflavored mesons $f_2(1950)$, $f_2(2150)$ and $\rho(2150)$ are considered.
The $0^{++}$ partial wave is modeled using a model-independent (MI) approach, as several states that could contribute to this region are  not fully  experimentally established~\cite{PDG2026}.  A cubic spline approach similar to Ref.~\cite{LHCb-PAPER-2022-027} is used. Twelve knot points are assigned, each carrying a  complex amplitude, distributed in the $\proton\antiproton$ mass spectrum 
with denser spacing near threshold and progressively wider intervals at higher masses. 
In addition, a nonresonant (NR) S-wave $\proton\antiproton$ component is considered,
whose  matrix element is similar to that in Eq.~\ref{eq:matrix_element}, with the relativistic Breit--Wigner function replaced by an exponential function of $m_{\proton\antiproton}^2$ as in Ref.~\cite{LHCb-PAPER-2016-061}.

For the $Y$ decay chain, the nonstrange singly charmed baryons \qnLc{2765}, \qnLc{2860} and \qnLc{2880} are included in the baseline model.  
For the \qnLc{2860} and \qnLc{2880} states, a relativistic Breit--Wigner function is used to describe their mass-dependent amplitudes, with the mass and width parameters fixed to the known values~\cite{PDG2026}. For the \qnLc{2765} state, whose mass is below the  \Dz \proton threshold, a Flatt\'{e} function~\cite{Flatte:1976xu} is used instead.
The \qnLc{2940} state, although experimentally established~\cite{PDG2026}, is not included in the baseline model as it is found to have small contribution to the $\btodpp$ decay, 
in terms of both the fit fraction and improvement of the fit likelihood.
Three new additional components are added to the baseline model to describe several enhancements in the Dalitz plot shown in Fig.~\ref{fig:massfit}. They are the narrow \Dz\proton low-mass near-threshold enhancement, the broad \Dz\proton low-mass band extending to about  $9\gevgev$ which is hard to explain as a consequence of any established excited $\Lc$ or $\Sigmac$ states, and the \Dz\proton band at $10\gevgev$. Mass-dependent amplitudes of all these additional states are described using relativistic Breit--Wigner functions, with masses and widths floating in amplitude fits.

\begin{figure}[tb]
  \begin{center}
    \includegraphics[width=0.45\linewidth]{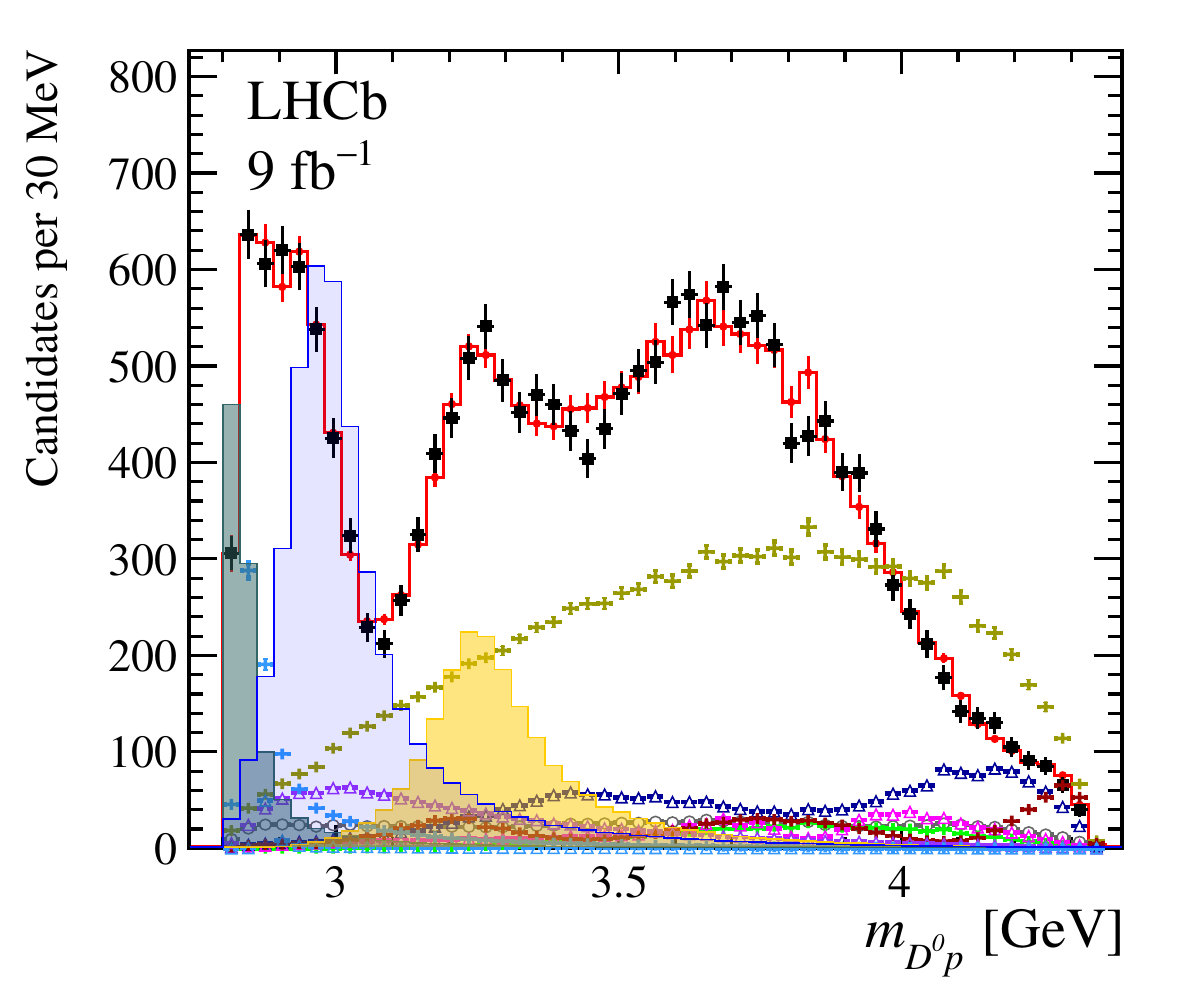}
    \includegraphics[width=0.45\linewidth]{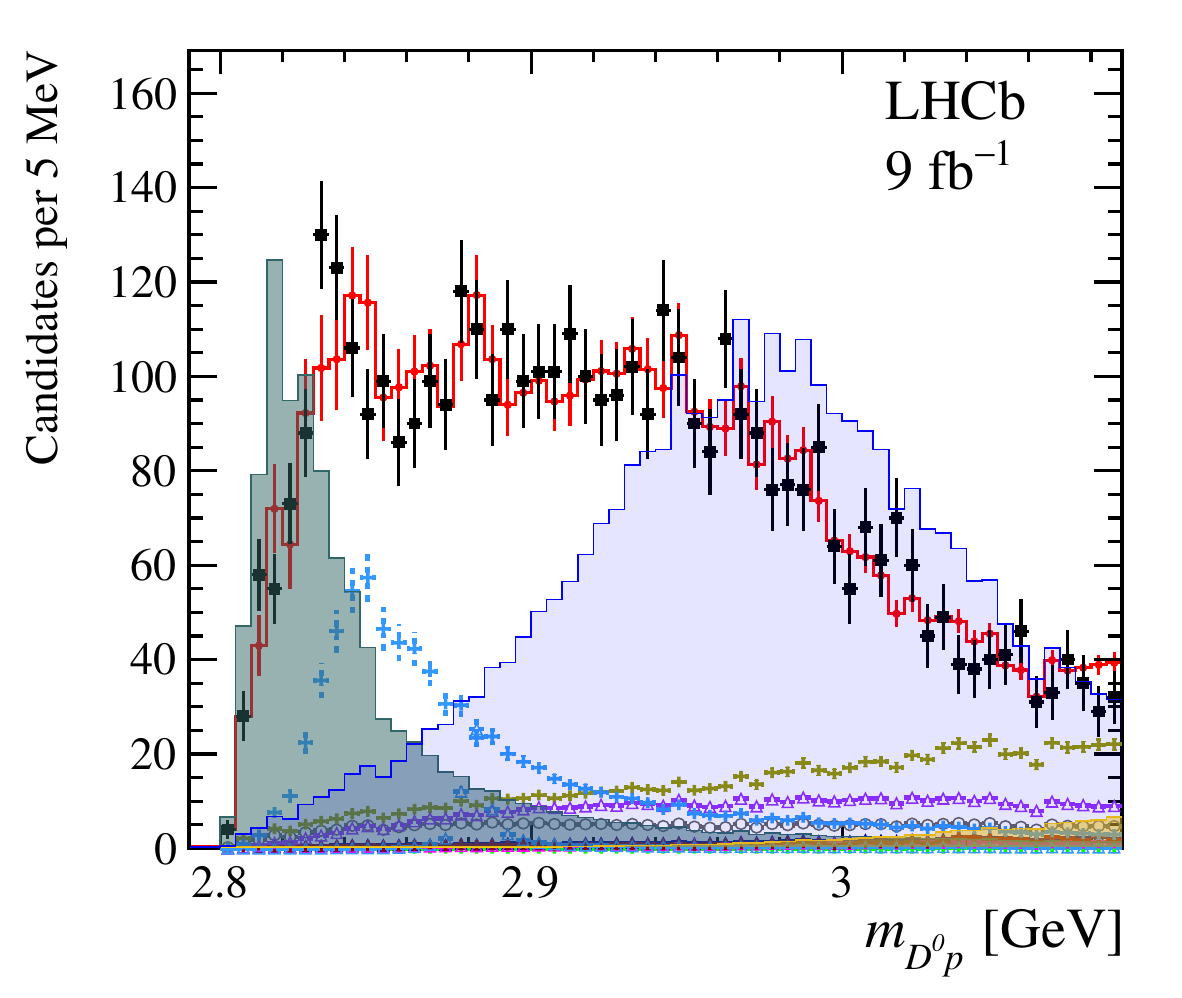}\\
    \includegraphics[width=0.45\linewidth]{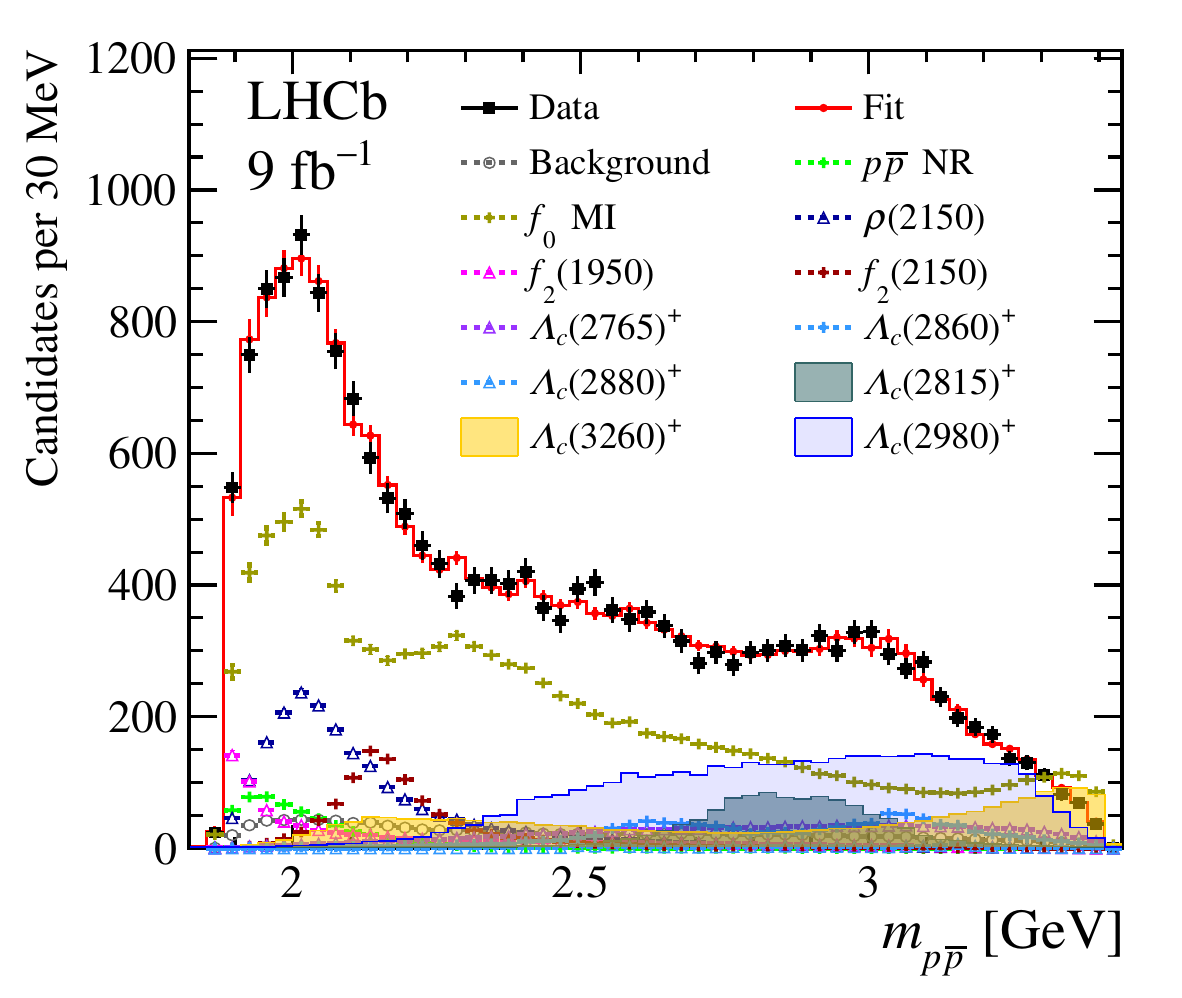}
    \includegraphics[width=0.45\linewidth]{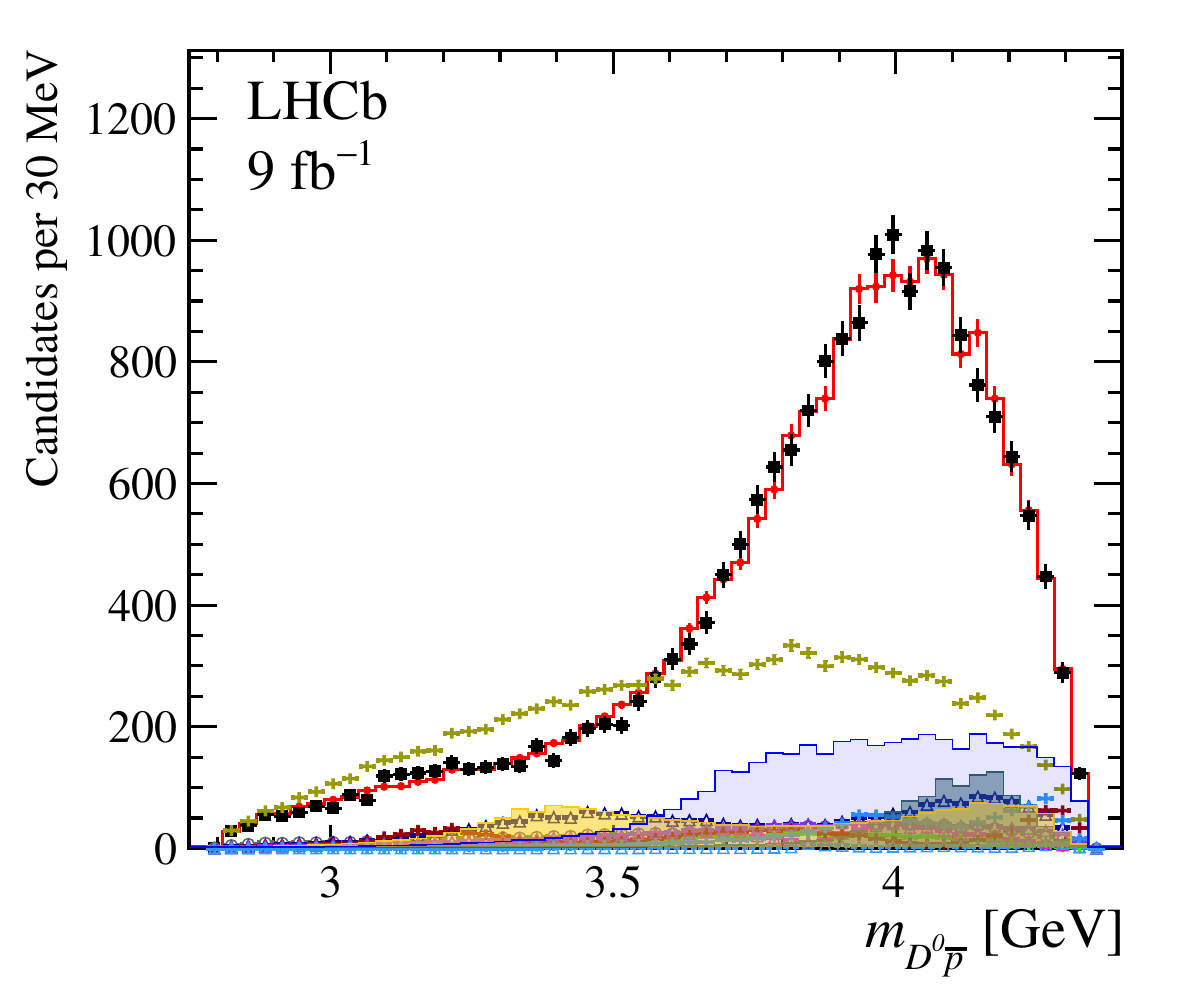}
    \vspace*{-0.5cm}
  \end{center}
  \caption{
   Invariant-mass distributions of $\Dz \proton$ in (top left) full range and (top right) the near-threshold region, (bottom left) $\proton \antiproton$ and (bottom right) $\Dz \antiproton$  for the $\btodpp$ candidates compared with the fit results of the baseline model.}
  \label{fig:fitresult}
\end{figure}

Figure~\ref{fig:fitresult} displays the \Dz \proton and \proton\antiproton mass distributions overlaid with the fit results of the baseline model, showing a good agreement with the data. 
For the spin-parity assignment of the additional states in the baseline model, the $\nicefrac{1}{2}^{\pm}$, $\nicefrac{3}{2}^{\pm}$, and $\nicefrac{5}{2}^{\pm}$ hypotheses  are tested, and the assignment resulting in the maximum likelihood values is used. 
The masses, widths and spin-parity quantum numbers obtained for the three additional \Dz\proton components are shown in Table~\ref{tab:fitresult}, with statistical uncertainties determined via the bootstrap method~\cite{efron:1979}. These three states are provisionally named as \Lcone, \Lcthr, and \Lctwo  according to their measured masses. Since their isospin is not determined in this analysis, the interpretations as \Sigmacp resonances cannot be excluded. 
When estimating their significances, twice the log-likelihood difference, $\Delta 2\ln \mathcal{L}$, is assumed to follow a \chisq distribution with degrees of freedom equal to twice the reduction in the number of floating parameters to take into account the look-elsewhere effect~\cite{Wilks:1938dza, 10.1214/08-AOAS163}. High statistical significances over $9\sigma$ are found for all these three additional states. The  robustness of those significances is tested by examining the significances using alternative models described below.

\renewcommand{\arraystretch}{1.3}  
\begin{table}[tb]
  \caption{
    Fit results for the three \Dz\proton components added to the baseline model with preferred spin-parity assignments. The  \Lcthr and \Lctwo components correspond to two new states, while the interpretation of the \Lcone structure is discussed in the text. The first and second uncertainties of the masses and widths are statistical and systematic, respectively.}
    \vspace{-0.5cm}
\begin{center}
\begin{tabular}{ll r@{}c@{}c r@{}c@{}c}
    \hline
    Component & $J^{P}$ & \multicolumn{3}{c}{Mass $[\!\mev]$} & \multicolumn{3}{c}{Width $[\!\mev]$} \\
    \hline
    $\Lcone$ & $\nicefrac{1}{2}^{-}$ & $2816$ & ${}\pm 5$ & ${}^{\:+\:\phz8}_{\:-\:13}$ & $29$ & ${}^{\:+\:7}_{\:-\:3}$ & ${}^{\:+\:\phz7}_{\:-\:12}$ \\
    $\Lcthr$ & $\nicefrac{1}{2}^{-}$ & $2977$ & ${}^{\:+\:5}_{\:-\:8}$ & ${}\pm 20$ & $139$ & ${}^{\:+\:\phz8}_{\:-\:15}$ & ${}^{\:+\:35}_{\:-\:31}$ \\
    $\Lctwo$ & $\nicefrac{3}{2}^{-}$ & $3261$ & ${}^{\:+\:8}_{\:-\:7}$ & ${}^{\:+\:20}_{\:-\:23}$ & $203$ & ${}\pm 16$ & ${}^{\:+\:38}_{\:-\:41}$ \\
    \hline
\end{tabular}
  \end{center}
\label{tab:fitresult}
\end{table}

The resonant nature of the \Lcone structure, which lies close to the \Dz\proton threshold, is further tested by replacing its relativistic Breit--Wigner amplitude with a NR parameterisation of an exponential function of $m^2(\Dz\proton)$ as in Ref.~\cite{LHCb-PAPER-2016-061}. 
The likelihood difference between the two descriptions is only about two units, which is not sufficient to exclude the NR interpretation.
A separate alternative model includes the $\qnSc{2800}$ state reported by the Belle collaboration~\cite{PhysRevLett.94.122002} in the decay amplitude, whose mass and width is close to that of  the \Lcone state in Table~\ref{tab:fitresult}.
With the baseline model, the significance of the $\qnSc{2800}$ state is below $5\sigma$. However, when the $\qnSc{2800}$ state is added with  mass and width limited to within $\pm 3\sigma$ around the known values~\cite{PhysRevLett.94.122002}, 
the significance of the  \Lcone  state is reduced to $3.6\sigma$ while for \Lcthr and \Lctwo states it remains above 10$\sigma$.
With the current data and model, it is hard to distinguish between the \Lcone and $\qnSc{2800}$ contributions.
Another set of alternative models is built to probe other potential resonance-like contributions not included in the baseline model. A scan is performed over the $\Dz\proton$ invariant-mass range $[2800,\,3590]\mev$ with a $5\mev$ step size.
At each step, an extra state with fixed mass and floating width, and with spin assignments $\nicefrac{1}{2}^{\pm}$ and $\nicefrac{3}{2}^{+}$, is included. 
The highest significance of 4.3$\sigma$ is obtained for a state with a mass of 3390\mev and spin-parity of $\nicefrac{1}{2}^-$.
With its inclusion, the significance of the \Lctwo state decreases to $8.6\sigma$. 
None of these alternative contributions are retained in the baseline model, and the associated systematic uncertainties are assigned.

The significance of rejecting alternative \(J^P\) hypotheses is estimated by assuming that the \(\Delta(2\ln \mathcal{L})\) between the baseline and alternative hypotheses follows a \(\chi^2\) distribution with one degree of freedom, and the resulting significance value is given by $\sqrt{\Delta(2\ln \mathcal{L})}$. 
For the \Lctwo component, all alternative hypotheses are rejected with a significance of more than $5\sigma$. For the \Lcone  component, the hypothesis of $J^P=\nicefrac{3}{2}^+$ is excluded at  $3.3\sigma$, with all other hypotheses rejected with a significance of more than $5\sigma$. For the $\Lcthr$ component, the hypothesis of $J^P=\nicefrac{1}{2}^+$  is excluded at $4.3\sigma$, with the rest of the hypotheses rejected with a significance of more than $5\sigma$.

Systematic uncertainties assigned to the \Lcthr and \Lctwo masses and widths are estimated by considering alternative amplitude models or settings compared to those under the baseline configurations.  For systematic uncertainties where both positive and negative deviations exist, asymmetric uncertainties are assigned.  
The uncertainty associated with possible additional resonances is evaluated using the mass-scan procedure described above. 
The spin-parity assignments that are not excluded over 5$\sigma$, \ie $J^P(\Lcone)=\nicefrac{3}{2}^+$ and $J^P(\Lcthr)=\nicefrac{1}{2}^+$, are considered as an alternative to the baseline model and the difference of the fit parameters between the two models is considered as systematic uncertainties. 
Another alternative model is evaluated, wherein the MI $X$-chain component is completely substituted by a set of $J^P=0^+$ unflavored mesons: the $a_0(1950)$, $f_0(2020)$, $f_0(2100)$, $f_0(2200)$, $f_0(2330)$, and $f_0(2470)$ states.
To evaluate the intrinsic fit bias, 3000 pseudodata samples are generated and then fitted with the baseline model.  
The bias, computed as the difference between the input values of the mass and width parameters and the mean values of the pseudoexperiment fit results is taken as systematic uncertainties.
As an alternative setting of parameter values in the baseline model, all fixed masses and widths are varied within their uncertainties, and the Blatt--Weisskopf barrier factor is varied to 1.5$\gev^{-1}$ and 4.5$\gev^{-1}$. 
Other sources of systematic uncertainties include the parameterisation of the NR $\proton\antiproton$ component, the correction of kinematic distributions in simulation, the data-simulation discrepancy of trigger responses, and the statistical fluctuation of the simulated samples. The systematic uncertainties are summarized in Table~\ref{tab:systematic}, and  individual uncertainties are combined using the approach in Ref.~\cite{Barlow:2024iwp}.

In summary, an amplitude analysis of \btodpp decays is performed for the first time based on the $\proton\proton$ collision data collected by the LHCb experiment, corresponding to an integrated luminosity of 9\invfb. Two new charmed baryons, named  \Lcthr and \Lctwo, are observed with statistical significances over $10\sigma$. 
The spin-parity of the \Lctwo state is measured to be $\nicefrac{3}{2}^-$ with other assumptions rejected by more than 5$\sigma$. The preferred spin-parity of the \Lcthr state is $\nicefrac{1}{2}^-$; the $\nicefrac{1}{2}^+$ assumption is rejected by more than $4\sigma$ with others rejected by more than 5$\sigma$. 
The mass and width of the \Lcthr and \Lctwo states are measured to be 
\begin{equation}
 \begin{aligned}
M(\PLambda_c(2980)^+) &= 2977^{\:+\:5}_{\:-\:8} \pm 20\mev, \quad \Gamma(\PLambda_c(2980)^+) = 139^{\:+\:\phz8\:+\:35}_{\:-\:15\:-\:31}\mev, \\
M(\PLambda_c(3260)^+) &= 3261^{\:+\:8\:+\:20}_{\:-\:7\:-\:23}\mev, \quad \Gamma(\PLambda_c(3260)^+) = 203 \pm 16 {}^{\:+\:38}_{\:-\:41}\mev,
 \end{aligned}
\end{equation}
where the first uncertainties are statistical and the second systematic. 
The measured properties of the \Lcthr state are consistent with the $\PLambda_c(\nicefrac{1}{2}^-,2P)$ state~\cite{Ebert:2011kk}. For the \Lctwo state, it could be a candidate of a $\PLambda_c(\nicefrac{3}{2}^-,3P)$ state~\cite{Ebert:2011kk}, and it is also consistent with a $\D^* \Deltares$ hadronic molecule~\cite{Ortega:2014eoa}. The measured mass and width of the \Lctwo state are consistent with that of the candidate charm baryon at $3.2$\gev, reported previously in a $\Dz\proton$ mass-spectrum analysis~\cite{PhysRevD.89.034005} of the \babar $\btodpp$ data~\cite{PhysRevD.85.092017}. If they are the same state, the measured \Lctwo spin-parity in this Letter disfavors its interpretations as a $2D$ or $1F$ $\Lc$ resonance~\cite{Chen:2014nyo}.
In addition, a structure with high statistical significance is  seen at $m(\Dz\proton)=2815$\mev.
However, its resonant nature is not established, since the NR \Dz\proton interpretation cannot be excluded.
If interpreted as a resonance, 
it cannot be unambiguously distinguished from the known $\qnSc{2800}$ state~\cite{PhysRevLett.94.122002}.

\newcommand{\alignedpm}[2]{%

  \makebox[2.7em][c]{%

    \ensuremath{%

      \vphantom{\pm 00}%

      \smash{\raisebox{-0.2ex}{${}^{\:+\:#1}_{\:-\:#2}$}}%

    }%

  }%
}

\renewcommand{\arraystretch}{1.2}  
\begin{table}[tb]
  \caption{Summary of the systematic uncertainties on the mass and width of the two new singly charmed states.}
\label{tab:systematic}
  \begin{center}
   \begin{tabular}{l|c|c|c|c}
    \toprule
    Source & \multicolumn{1}{c|}{$M_{\Lcthr}$} & \multicolumn{1}{c|}{$\Gamma_{\Lcthr}$} & \multicolumn{1}{c|}{$M_{\Lctwo}$} & \multicolumn{1}{c}{$\Gamma_{\Lctwo}$} \\
    & \multicolumn{1}{c|}{$[\!\mev]$} & \multicolumn{1}{c|}{[$\!\mev$]} & \multicolumn{1}{c|}{[$\!\mev$]} & \multicolumn{1}{c}{[$\!\mev$]} \\
    \midrule
    Additional states      & $\pm 15$ & \alignedpm{27}{20} & \alignedpm{\phz6}{15}    & \alignedpm{\phz6}{25}    \\
    \Lcone spin parity     & $\pm 11$ & $\pm 14$ & $\pm 4$ & $\pm 9$ \\
    \Lcthr spin parity     & $\pm1$ & $\pm4$ & $\pm12$ & $\pm25$ \\
    Modeling of $0^{++}$ $\proton\antiproton$ component & $\pm3$ & $\pm10$ & $\pm8$ & $\pm2$ \\
    Fit bias               & $\pm4$ & $\pm8$ & $\pm4$ & $\pm1$ \\
    Fixed masses and widths& \alignedpm{4}{3}    & \alignedpm{1}{5} & \alignedpm{\phz3}{10} & \alignedpm{5}{4} \\
    Blatt--Weisskopf factor& $\pm4$ & $\pm9$ & $\pm5$ & $\pm23$ \\
    Modeling of NR $\proton\antiproton$ & $<1$ & $<1$ & $\pm1$ & $\pm1$ \\
    Simulation             & $\pm4$ & $\pm7$ & $\pm4$ & $\pm6$ \\
    \midrule
    Total & $\pm 20$ & \alignedpm{35}{31} & \alignedpm{20}{23} & \alignedpm{38}{41}\\
    \bottomrule
  \end{tabular}
  \end{center}
\end{table}

\section*{Acknowledgements}
%
%
We express our gratitude to our colleagues in the CERN
accelerator departments for the excellent performance of the LHC. We
thank the technical and administrative staff at the LHCb
institutes.
We acknowledge support from CERN and from the national agencies:
ARC (Australia);
CAPES, CNPq, FAPERJ and FINEP (Brazil); 
MOST and NSFC (China); 
CNRS/IN2P3 and CEA (France);  
BMFTR, DFG and MPG (Germany);
NKFIH (Hungary);              
INFN (Italy); 
NWO (Netherlands); 
MNiSW and NCN (Poland); 
MEC/IFA (Romania); 
MICIU and AEI (Spain);
SNSF and SER (Switzerland); 
NASU (Ukraine); 
STFC (United Kingdom); 
DOE NP and NSF (USA).
We acknowledge the computing resources that are provided by ARDC (Australia), 
CBPF (Brazil),
CERN, 
IHEP and LZU (China),
IN2P3 (France), 
KIT and DESY (Germany), 
INFN (Italy), 
SURF (Netherlands),
Polish WLCG (Poland),
IFIN-HH (Romania), 
PIC (Spain), CSCS (Switzerland), 
GridPP (United Kingdom),
and NSF (USA).  
We are indebted to the communities behind the multiple open-source
software packages on which we depend.
Individual groups or members have received support from
RTP (Australia), 
FWO Odysseus grant G0ASD25N (Belgium), 
Key Research Program of Frontier Sciences of CAS, CAS PIFI, CAS CCEPP (China); 
Minciencias (Colombia);
EPLANET, Marie Sk\l{}odowska-Curie Actions, ERC and NextGenerationEU (European Union);
A*MIDEX, ANR, IPhU and Labex P2IO, and R\'{e}gion Auvergne-Rh\^{o}ne-Alpes (France);
Alexander-von-Humboldt Foundation (Germany);
ICSC (Italy); 
Severo Ochoa and Mar\'ia de Maeztu Units of Excellence, GVA, XuntaGal, GENCAT, InTalent-Inditex and Prog.~Atracci\'on Talento CM (Spain);
the Leverhulme Trust, the Royal Society and UKRI (United Kingdom).


\clearpage
\section*{End Matter}
\section{Fit fractions for baseline model}
The relative size of a contribution labeled as $i$ is characterised by its fit fraction, defined as 
\begin{equation}
    {\rm FF} \equiv \frac{\int |\mathcal{M}_i|^2 \hspace{0.1em} {\rm d} {\rm \Phi}}{\int |\mathcal{M}|^2 \hspace{0.1em} {\rm d} {\rm \Phi}},
\end{equation}
where $\mathcal{M}_i$ is the matrix element excluding all the other contributions and ${\rm \Phi}$ is the phase space. 
Fit fractions of all contributions in the baseline model are listed in Table~\ref{tab:ff_baseline}.
\begin{table}[ht]
    \centering
    \caption{Fit fractions of contributions in the baseline model.}
\renewcommand{\arraystretch}{1.3}
  \begin{tabular}{l r@{}c@{}c}
    \hline
    Component & \multicolumn{3}{c}{Fit fraction [\%]} \\
    \hline
    $f_2(2150)$             & $5.7$  & ${}^{\:+\:0.6}_{\:-\:0.7}$ & ${}^{\:+\:1.2}_{\:-\:1.3}$ \\
    $f_2(1950)$             & $4.4$  & ${}\pm 1.0$                & ${}^{\:+\:1.8}_{\:-\:2.2}$ \\
    $\rho(2150)$            & $11.5$ & ${}^{\:+\:1.8}_{\:-\:1.7}$ & ${}^{\:+\:3.4}_{\:-\:5.7}$ \\
    $f_0$ MI                & $59$ & ${}^{\:+\:3}_{\:-\:9}$ & ${}^{\:+\:10}_{\:-\:21}$ \\
    $\proton\antiproton$ NR & $3.1$  & ${}^{\:+\:1.4}_{\:-\:1.5}$ & ${}^{\:+\:9.6}_{\:-\:2.9}$ \\
    $\qnLc{2860}$           & $5.2$  & ${}^{\:+\:0.9}_{\:-\:1.1}$ & ${}^{\:+\:1.7}_{\:-\:2.7}$ \\
    $\qnLc{2880}$           & $0.3$  & ${}\pm 0.1$                & ${}\pm 0.3$ \\
    $\qnLc{2765}$           & $6$  & ${}^{\:+\:8}_{\:-\:2}$ & ${}^{\:+\:25}_{\:-\:10}$ \\
    $\Lcone$                & $5.5$  & ${}^{\:+\:0.8}_{\:-\:1.5}$ & ${}^{\:+\:2.3}_{\:-\:4.8}$ \\
    $\Lctwo$                & $10.4$ & ${}^{\:+\:1.2}_{\:-\:0.9}$ & ${}^{\:+\:2.7}_{\:-\:1.9}$ \\
    $\Lcthr$                & $21$ & ${}^{\:+\:2}_{\:-\:5}$ & ${}^{\:+\:\phz5}_{\:-\:13}$ \\
    \hline
    Total                   & $132$ & ${}^{\:+\:\phz9}_{\:-\:11}$ & ${}^{\:+\:30}_{\:-\:29}$ \\
    \hline
    \end{tabular}
    \normalsize
    \label{tab:ff_baseline}
\end{table}

\section{\boldmath Knot points for the $0^{++}$ $\proton\antiproton$ component}
A cubic spline approach  is used to model the mass-dependent amplitude of the $0^{++}$ $\proton\antiproton$ component. 
Twelve knot points are assigned, distributed in the $\proton\antiproton$ mass spectrum at \mbox{$m_{\proton\antiproton} = \{1.877,\, 1.9,\, 1.925,\, 1.95,\, 1.975,\, 2.0,\, 2.1,\, 2.2,\, 2.5,\, 2.8,\, 3.1,\, 3.4\}\gev$}.

\clearpage



\addcontentsline{toc}{section}{References}
\bibliographystyle{LHCb/LHCb}
\bibliography{main,LHCb/standard,LHCb/LHCb-PAPER,LHCb/LHCb-CONF,LHCb/LHCb-DP,LHCb/LHCb-TDR,LHCb/LHCb-PUB}

\newpage 
\centerline
{\large\bf LHCb collaboration}
\begin
{flushleft}
\small
R.~Aaij$^{38}$\lhcborcid{0000-0003-0533-1952},
M.~Abdelfatah$^{69}$,
A.S.W.~Abdelmotteleb$^{57}$\lhcborcid{0000-0001-7905-0542},
C.~Abellan~Beteta$^{51}$\lhcborcid{0009-0009-0869-6798},
F.~Abudin\'en$^{59}$\lhcborcid{0000-0002-6737-3528},
T.~Ackernley$^{61}$\lhcborcid{0000-0002-5951-3498},
A.A.~Adefisoye$^{69}$\lhcborcid{0000-0003-2448-1550},
B.~Adeva$^{47}$\lhcborcid{0000-0001-9756-3712},
M.~Adinolfi$^{55}$\lhcborcid{0000-0002-1326-1264},
P.~Adlarson$^{87,42}$\lhcborcid{0000-0001-6280-3851}
% ...

{\footnotesize \it

% ...
$^{38}$Nikhef National Institute for Subatomic Physics, Amsterdam, Netherlands\\
% ...
$^{42}$National Center for Nuclear Research (NCBJ), Warsaw, Poland\\
% ...
$^{47}$Instituto Galego de F{\'\i}sica de Altas Enerx{\'\i}as (IGFAE), Universidade de Santiago de Compostela, Santiago de Compostela, Spain\\
% ...
$^{51}$Physik-Institut, Universit{\"a}t Z{\"u}rich, Z{\"u}rich, Switzerland\\
% ...
$^{55}$H.H. Wills Physics Laboratory, University of Bristol, Bristol, United Kingdom\\
% ...
$^{57}$Department of Physics, University of Warwick, Coventry, United Kingdom\\
% ...
$^{59}$School of Physics and Astronomy, University of Edinburgh, Edinburgh, United Kingdom\\
$^{60}$School of Physics and Astronomy, University of Glasgow, Glasgow, United Kingdom\\
$^{61}$Oliver Lodge Laboratory, University of Liverpool, Liverpool, United Kingdom\\
% ...
$^{69}$Syracuse University, Syracuse, NY, United States\\
% ...
$^{87}$Department of Physics and Astronomy, Uppsala University, Uppsala, Sweden, associated to $^{60}$\\
% ...
}
\end{flushleft}

\end{document}